\documentclass[reprint,aps,pre,superscriptaddress]{revtex4-2}
\usepackage{graphicx}
\usepackage{amsmath,amssymb,amsthm}
\usepackage{xcolor,tikz,booktabs}
\usetikzlibrary{positioning}
\usepackage[colorlinks=true,linkcolor=blue!50!black,citecolor=blue!50!black]{hyperref}
\newcommand{\sgn}{\operatorname{sgn}}
\newcommand{\Neigh}{\mathcal N}
\newcommand{\Iset}{\mathcal I}
\newcommand{\bsig}{\boldsymbol{\sigma}}
\newcommand{\lifegrid}[3]{%
  \begin{scope}[shift={(#1,#2)}]
    \foreach \v [count=\k from 0] in {#3}{%
      \pgfmathtruncatemacro{\gx}{mod(\k,3)}%
      \pgfmathtruncatemacro{\gy}{2-int(\k/3)}%
      \ifnum\v=1 \def\cellfill{black}\else \def\cellfill{white}\fi
      \filldraw[draw=black!55,line width=0.3pt,fill=\cellfill] (\gx,\gy) rectangle ++(1,1);
    }%
    \draw[red!75!black,line width=0.9pt] (1,1) rectangle ++(1,1);
  \end{scope}}
\begin{document}
\title{Mapping of Binary Cellular Automata to Synchronous Update Dynamics of Ising Models with Nonlinear Feedback}
\author{Zi-Heng Zhu}
\email{zhuziheng24@gscaep.ac.cn}
\affiliation{Graduate School of China Academy of Engineering Physics, Beijing 100193, China}
\author{Yu Chen}
\affiliation{Graduate School of China Academy of Engineering Physics, Beijing 100193, China}
\begin{abstract}
Complex spatiotemporal behavior emerges from simple local rules in cellular automata (CA), motivating an interaction-based description of their dynamics.
We construct an exact mapping of finite-neighborhood binary CA to synchronous Ising-type local-field updates with state-dependent couplings.
Every binary rule admits a local field whose sign gives its output.
When an allowed local triangle is available at each site, we construct symmetric couplings that reproduce any chosen target field for every configuration.
For Conway's Game of Life (B3/S23), neighbor-count symmetry yields a quadratic field and a compact explicit coupling formula.
We verify the local-field identity, the complete truth table, and synchronous evolution, and characterize the coupling range.
The update follows a gradient, but no single energy functional decreases along the trajectory.
This exact interaction-based representation provides a starting point for studying how Life's spatiotemporal structures relate to its encoded couplings.
\end{abstract}
\maketitle

\section{Introduction}\label{sec:intro}
Von Neumann studied cellular automata (CA) to ask whether a machine made of finite-state, locally interacting parts could reproduce itself~\cite{vonNeumann1966}.
CA provide a precise setting in which synchronous local updates can generate collective spatiotemporal behavior.
Conway's Game of Life became widely studied after Gardner introduced it~\cite{Gardner1970}.
Its two states and single local rule support stationary structures, oscillators, and propagating patterns.
Wolfram systematically studied one-dimensional CA and found diverse space-time behavior under simple rules~\cite{Wolfram1983,Wolfram1984}.
The proliferation of such structures from one local rule has long been attributed to the locality of the update, but a general physical account that connects a given rule to the structures it organizes is still missing.

Several lines of work approach this question within statistical mechanics.
Schulman and Seiden analyzed the statistical mechanics of a dynamical system based on Life~\cite{SchulmanSeiden1978}.
Bennett and Grinstein argued that irreversibility can stabilize complex and nonergodic behavior in locally interacting discrete systems~\cite{BennettGrinstein1985}.
Coarse-graining yields reduced descriptions that reproduce the large-scale behavior of CA whose microscopic dynamics is computationally irreducible~\cite{IsraeliGoldenfeld2004}, while local causal states identify coherent structures as localized deviations from hidden spatiotemporal symmetries, using observed spacetime data alone~\cite{RupeCrutchfield2018}.
These studies describe the dynamics, its statistics, or the structures it produces.
None of them writes the update itself as a set of interactions.

The Ising model offers the opposite starting point: the interactions are written down explicitly, and the question is what collective behavior they generate.
In two dimensions the model is exactly solvable~\cite{Onsager1944}, and the renormalization group explains why its critical behavior is shared across a universality class~\cite{WilsonKogut1974}.
The step from ordering to computation uses the same structure: Hopfield showed that symmetric couplings among binary units support collective computation and associative memory, with the stored patterns becoming minima of an energy landscape~\cite{Hopfield1982}.
Modern Hopfield networks with continuous states have an update rule equivalent to transformer attention~\cite{Ramsauer2021}.
In all of these the couplings are fixed in advance and the collective behavior is a property of the resulting landscape.

CA and Ising models have been connected in different ways.
Creutz used deterministic CA dynamics to simulate an Ising model~\cite{Creutz1986}.
Domany and Kinzel related probabilistic CA to the equilibrium statistics of an Ising model in one higher dimension~\cite{DomanyKinzel1984}.
Probabilistic CA have also been treated as statistical-mechanical systems in their own right~\cite{GrinsteinJayaprakashHe1985}.
Kinetic Ising models show that the update scheme belongs to the dynamics rather than to the energy: with self-interaction, sequential and parallel updating obey different equilibrium distributions~\cite{NareddyMachta2020}.
In these connections one model is used to simulate or to characterize the other, and the couplings stay fixed.
Here they depend on the configuration instead, so that the field is rebuilt from the state it acts on; this nonlinear feedback is what carries the rule, and reciprocity is imposed as an additional constraint.
The question is whether couplings of this kind can implement a prescribed deterministic binary CA rule through synchronous local-field updates on the same lattice, for every input configuration.

We first express a binary rule as the sign of a local field and compare this representation with exact polynomial interpolation (Sec.~\ref{sec:sgn}).
We construct state-dependent couplings that generate any chosen target field (Sec.~\ref{sec:recip}).
We then use the neighbor-count symmetry of Life to obtain a quadratic field and a compact explicit coupling formula (Sec.~\ref{sec:life}).
The mapping supplies a concrete interaction-based framework for future studies of Life's spatiotemporal structures.
Explaining how particular structures emerge from the encoded couplings requires further analysis.
Appendix~\ref{app:eca-ising} gives five one-dimensional examples, and Appendix~\ref{app:compact-five} gives Life and four other two-dimensional rules.

\section{Binary cellular automata}\label{sec:ca}

Let $V$ be a set of sites carrying binary states $\sigma_i\in\{+1,-1\}$.
At each site $i$, a finite input set $\Iset(i)\subseteq V$ specifies which states are read by the local rule $f_i$:
\begin{equation}
\begin{aligned}
f_i &: \{\pm1\}^{|\Iset(i)|}\to\{\pm1\},\\
\sigma_i(t+1)&=f_i(\{\sigma_j(t)\}_{j\in\Iset(i)}).
\end{aligned}
\label{eq:carule}
\end{equation}

Three properties of Eq.~\eqref{eq:carule} matter below.

\textbf{Locality.} The output at $i$ depends only on the states in the finite set $\Iset(i)$ at the preceding time.

\textbf{Spatial homogeneity.} The rule is invariant under translations of the lattice: one function $f$ is applied at every site, with the input neighborhood shifted together with the site. Equation~\eqref{eq:carule} allows $f_i$ to depend on the site; homogeneity is the special case of a single rule, $f_i=f$.

\textbf{Synchronous updating.} All outputs at time $t+1$ are evaluated from the same configuration at time $t$ and then assigned together.
Sequential updates can produce a different dynamics because later sites may read already-updated states.

The size of this rule family follows from the input set: a site reads $N=|\Iset(i)|$ binary variables, so its rule has $2^N$ input configurations and there are $2^{2^N}$ possible rules.
A one-dimensional radius-one rule therefore has $256$ possibilities; a rule reading a central site and its eight Moore neighbors has $2^{512}$.
A rule that depends only on the number of neighbors in the $+1$ state, together with the central state, belongs to a much smaller family.
Life is the running example of this paper: it depends only on the number $n_i$ of living neighbors and on the central state.
Its B3/S23 rule updates the two-dimensional Moore neighborhood synchronously, and we write $+1$ for a living cell and $-1$ for a dead one.
The label records the rule: a dead site is born with exactly three living neighbors, and a living site survives with two or three.
Figure~\ref{fig:life-boards} shows local cases of birth, survival, and death.

\begin{figure}[tbp]
\centering
\resizebox{\columnwidth}{!}{%
\begin{tikzpicture}[x=0.65cm,y=0.65cm]
  \lifegrid{0}{4}{1,1,0,1,0,0,0,0,0}
  \lifegrid{3.8}{4}{1,1,0,1,1,0,0,0,0}
  \lifegrid{7.6}{4}{1,0,0,0,1,0,0,0,0}
  \node[anchor=north,align=center,font=\scriptsize] at (1.5,3.8) {Birth\\[1pt]$n=3$, alive};
  \node[anchor=north,align=center,font=\scriptsize] at (5.3,3.8) {Survival\\[1pt]$n=3$, alive};
  \node[anchor=north,align=center,font=\scriptsize] at (9.1,3.8) {Isolation\\[1pt]$n=1$, dead};
  \lifegrid{0}{-1}{1,1,0,0,0,0,0,0,0}
  \lifegrid{3.8}{-1}{1,1,0,0,1,0,0,0,0}
  \lifegrid{7.6}{-1}{1,1,0,1,1,0,1,0,0}
  \node[anchor=north,align=center,font=\scriptsize] at (1.5,-1.2) {Remains dead\\[1pt]$n=2$, dead};
  \node[anchor=north,align=center,font=\scriptsize] at (5.3,-1.2) {Survival\\[1pt]$n=2$, alive};
  \node[anchor=north,align=center,font=\scriptsize] at (9.1,-1.2) {Overcrowding\\[1pt]$n=4$, dead};
\end{tikzpicture}
}
\caption{Six local cases of Life (B3/S23). Black and white cells are alive and dead, respectively; the red outline marks the central site $i$. Each board shows the number $n_i$ of living neighbors and the next state. }
\label{fig:life-boards}
\end{figure}

\section{Mapping general binary rules to Ising dynamics}\label{sec:mapping}

Equation~\eqref{eq:carule} is a map on a finite set of inputs, so its output can be represented in two ways: as an exact polynomial, which for one-dimensional rules can be written in closed form~\cite{GarciaMorales2012}, or as the sign of a real field that is free to differ from $\pm1$.
We use the second, because a field can be generated as a sum of couplings, which is what turns the rule into an interaction.

\begin{center}
\resizebox{\columnwidth}{!}{%
\begin{tikzpicture}[>=stealth]
  \node[draw,rounded corners,align=center,text width=3.6cm,minimum height=1.1cm] (rule) at (0,0)
    {Local rule\\$f_i:\{\pm1\}^N\to\{\pm1\}$};
  \node[draw,rounded corners,align=center,text width=3.3cm,minimum height=1.1cm] (field) at (4.3,1.15)
    {Local field $h_i$\\$\sgn h_i=f_i$};
  \node[draw,rounded corners,align=center,text width=3.3cm,minimum height=1.1cm] (cont) at (4.3,-1.15)
    {Continuation $f$\\$f=f_i$ on $\{\pm1\}^N$};
  \node[draw,rounded corners,align=center,text width=4.2cm,minimum height=1.1cm] (coupling) at (9.4,0)
    {Couplings\\$h_i=h_i^{(0)}+\sum_jJ_{ij}\sigma_j$};
  \draw[->,thick] (rule) -- (field);
  \draw[->,thick] (rule) -- (cont);
  \draw[->,thick] (field) -- (coupling);
\end{tikzpicture}
}
\end{center}

\subsection{Constructing the local field}\label{sec:sgn}

The field is built site by site; fix a site $i$.
The binary rule $f_i$ has a unique multilinear continuation $f$ that agrees with it on every binary configuration of the neighborhood.
Values of $f$ between binary inputs do not define additional CA states.
The Walsh--Fourier basis gives~\cite{ODonnell2014}
\begin{align}
f[\bsig]&=\sum_{A\subseteq\Iset(i)}d_{i,A}\prod_{k\in A}\sigma_k,\label{eq:walshfield}\\
d_{i,A}&=2^{-|\Iset(i)|}\sum_{\boldsymbol\tau\in\{\pm1\}^{|\Iset(i)|}}
f_i[\boldsymbol\tau]\prod_{k\in A}\tau_k ,\label{eq:fieldcoef}
\end{align}
The $2^N$ coefficients are uniquely fixed by the $2^N$ binary configurations.
Thus every rule has an exact polynomial representation without $\sgn$.

This representation can require as many as $2^N$ nonzero coefficients, with $512$ candidate terms for $N=9$.
Because the multilinear monomials are linearly independent over the $2^N$ binary configurations, any nonzero coefficient perturbation breaks exact output equality at some input.

To implement the binary update, it is enough to choose a real field $h_i$ whose sign agrees with $f_i$ and prescribe
\begin{equation}
\sigma_i(t+1)=\sgn h_i[\bsig(t)] ,
\label{eq:cafield}
\end{equation}
We set $\sgn(0)=-1$ by convention, but use a strict sign representation with a nonzero field at every binary input:
\begin{equation}
f_i(\bsig)\,h_i(\bsig)>0,
\label{eq:signrepr}
\end{equation}
The $2^N$ equalities are replaced by strict inequalities.
The field need not equal $\pm1$; it only needs the correct sign at every binary input.
This relaxation does not guarantee a low-degree or sparse field for every rule.

Rule symmetries can reduce the number of independent coefficients in exact interpolation and guide the choice of the field.
For a rule invariant under permutations of its neighbors, the field can depend on their count $n$ and on any states singled out by the rule.
For a chosen field ansatz with $K$ terms, only those $K$ coefficients need to be specified.

For this fixed site, the minimum sign margin is
\begin{equation}
\gamma=\min_{\boldsymbol\sigma\in\{\pm1\}^{N}}f_i(\boldsymbol\sigma)h_i(\boldsymbol\sigma)>0 .
\label{eq:margin}
\end{equation}
If all basis functions have magnitude at most $1$ on binary inputs, coefficient errors satisfying $\sum_\alpha|\delta w_\alpha|<\gamma$ leave every sign unchanged.
If each of the $K$ coefficient errors is below $\epsilon$, a sufficient condition is
\begin{equation}
\epsilon<\frac{\gamma}{K}.
\label{eq:epsbound}
\end{equation}
Only the sign of the field enters the rule, so the rule is unchanged as long as every sign remains correct.
The margin gives a sufficient error bound for the chosen, normalized basis; it does not establish minimum polynomial degree or term count.

\subsection{Triangle construction of the couplings}\label{sec:recip}

We now ask for couplings on a given graph that produce a prescribed field $h_i[\bsig]$.
Fix an undirected set of allowed coupling edges and set $h_i^{(0)}=0$.
Suppose every site belongs to a local triangle whose three edges are allowed.
For any prescribed finite-neighborhood target fields $h_i[\bsig]$, we construct state-dependent couplings on those edges such that $J_{ij}=J_{ji}$ and $h_i[\bsig]=\sum_jJ_{ij}[\bsig]\sigma_j$ for every binary configuration.

\begin{proof}
For each site $u$, choose distinct local sites $a,b$ so that the edges $\{u,a\},\{u,b\},\{a,b\}$ are allowed.
Define the following coupling contribution for site $u$:
\begin{equation}
\begin{aligned}
\Delta J^{[u]}_{ua}=\Delta J^{[u]}_{au}&=\tfrac12\sigma_a h_u,\\
\Delta J^{[u]}_{ub}=\Delta J^{[u]}_{bu}&=\tfrac12\sigma_b h_u,\\
\Delta J^{[u]}_{ab}=\Delta J^{[u]}_{ba}&=-\tfrac12\sigma_u\sigma_a\sigma_b h_u.
\end{aligned}
\label{eq:triangleJ}
\end{equation}
All other matrix elements vanish.
The superscript $[u]$ labels the target site, both ends of an edge use the same $h_u$, and the contribution is symmetric.

Because $\sigma_a^2=\sigma_b^2=1$, this contribution gives the following fields at the three vertices:
\begin{align}
\sum_v\Delta J^{[u]}_{uv}\sigma_v
 &=\tfrac12\sigma_a^2h_u+\tfrac12\sigma_b^2h_u=h_u,\nonumber\\
\sum_v\Delta J^{[u]}_{av}\sigma_v
 &=\tfrac12\sigma_u\sigma_a h_u
   -\tfrac12\sigma_u\sigma_a\sigma_b^2h_u=0,\nonumber\\
\sum_v\Delta J^{[u]}_{bv}\sigma_v&=0.
\label{eq:trianglefields}
\end{align}
It gives zero field at every other site.
Let $J_{ij}=\sum_u\Delta J^{[u]}_{ij}$.
A sum of symmetric matrices is symmetric, and only the contribution labeled $[i]$ gives a nonzero field at site $i$.
Hence
\begin{equation}
J_{ij}=J_{ji},\qquad \sum_jJ_{ij}[\bsig]\sigma_j=h_i[\bsig].
\label{eq:recipgeneral}
\end{equation}
\end{proof}

\begin{figure}[t]
\centering
\begin{tikzpicture}[scale=1.15,>=stealth]
  \coordinate (i) at (0,1.9);
  \coordinate (a) at (-1.8,0);
  \coordinate (b) at (1.8,0);
  \draw[thick] (i)-- node[left,font=\scriptsize] {$\sigma_a h_u/2$} (a);
  \draw[thick] (i)-- node[right,font=\scriptsize] {$\sigma_b h_u/2$} (b);
  \draw[thick] (a)-- node[below,font=\scriptsize] {$-\sigma_u\sigma_a\sigma_b h_u/2$} (b);
  \fill (i) circle (2pt) node[above] {$u:\;h_u$};
  \fill (a) circle (2pt) node[left] {$a:\;0$};
  \fill (b) circle (2pt) node[right] {$b:\;0$};
\end{tikzpicture}
\caption{The three undirected edges and their couplings from Eq.~\eqref{eq:triangleJ}. Vertex labels show the resulting fields, as verified in Eq.~\eqref{eq:trianglefields}.}
\label{fig:triangle-field}
\end{figure}
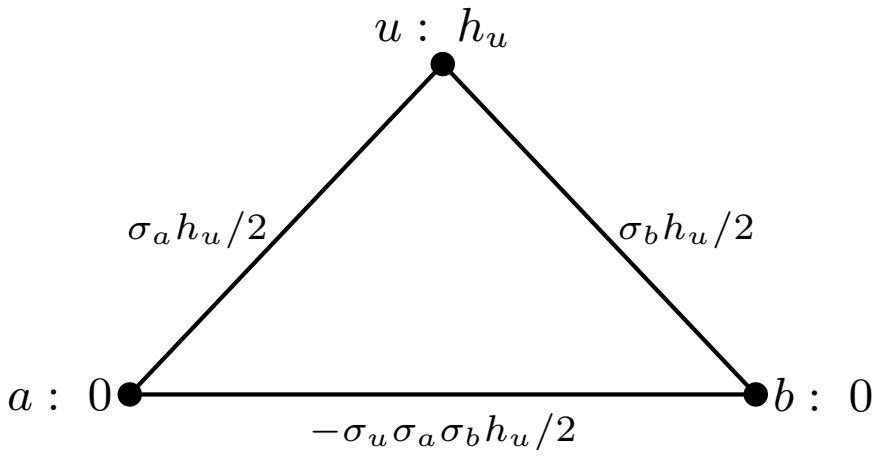
For a prescribed nonzero constant field $h_i^{(0)}$, use $h_i-h_i^{(0)}$ in Eq.~\eqref{eq:triangleJ}.
The update in Eq.~\eqref{eq:update} then reproduces Eq.~\eqref{eq:cafield} exactly.

The construction proves existence under the local-triangle condition, but it does not make the couplings unique or minimize their algebraic complexity.
Each edge contribution contains the full target field $h_u[\bsig]$; the formula chooses $J_{ij}$ rather than implementing an arbitrary preassigned coupling function.

For a two-dimensional Moore coupling graph, the eastern and northeastern neighbors of $i$ form an allowed triangle with $i$.
For a one-dimensional radius-one rule, the center and its two neighbors form an allowed triangle when the edge joining the neighbors at distance two is present.
Appendix~\ref{app:eca-ising} uses this construction for five elementary rules.

\subsection{Hamiltonian and synchronous local-field dynamics}\label{sec:ising}
The same couplings define an Ising-type energy functional for each configuration:
\begin{equation}
H[\bsig]=-\frac{1}{2}\sum_{i,j}J_{ij}[\bsig]\,\sigma_i\sigma_j-\sum_i h_i^{(0)}\sigma_i ,
\label{eq:ham}
\end{equation}
The factor $1/2$ counts each undirected edge once.
Because $J_{ij}$ depends on the spins, it can be expanded in spin products:
\begin{equation}
J_{ij}[\bsig]=J_{ij}^{(0)}+\sum_k J_{ij;k}^{(1)}\sigma_k+\sum_{k,l}J_{ij;kl}^{(2)}\sigma_k\sigma_l+\cdots .
\label{eq:Jexp}
\end{equation}
The expansion terminates because each coupling reads finitely many spins.
In Eq.~\eqref{eq:ham} the first-order term is multiplied by $\sigma_i\sigma_j$, so $J_{ij;k}^{(1)}\sigma_i\sigma_j\sigma_k$ is a three-spin interaction, the second order gives four-spin terms, and so on.

The dynamics are prescribed by the synchronous local-field update
\begin{equation}
\sigma_i(t+1)=\sgn\!\left[h_i^{(0)}+\sum_j J_{ij}[\bsig(t)]\,\sigma_j(t)\right]
\label{eq:update}
\end{equation}
All fields and couplings on the right-hand side are evaluated from the configuration at time $t$ before any spin is changed.
Equation~\eqref{eq:update} is Eq.~\eqref{eq:cafield} with the field written in terms of the couplings.

The local field is a gradient, but of an energy functional taken at the current configuration.
That functional is Eq.~\eqref{eq:ham} with $J_{ij}$ evaluated at $\bsig(t)$, so the step is a parallel gradient step on a landscape frozen at that instant.
Each spin follows the sign of its own gradient component, while the joint flip need not lower that frozen functional.
The full functional is not monotonic along the trajectory either, because changing a spin also changes the couplings that define it. For the same reason, its single-spin flip energy difference is not the local field.
What the update does use is the couplings it has just rebuilt: the configuration determines the couplings, they determine the field, and the field determines the next configuration.
This loop, from configuration to couplings to field and back, is the nonlinear feedback of the title.
Periodic and translating structures are therefore orbits of this map, not minima reached by a descent.
Explaining a particular structure still requires separate analysis of the couplings that support it.

\section{Example: Conway's Game of Life}\label{sec:life}

We now apply the construction to Life.
Exact interpolation gives the next state $\pm1$ at every local binary input.
Let $\Neigh(i)$ be the eight Moore neighbors of site $i$, and let $n_i$ count living neighbors.
Their magnetization is
\begin{equation}
S_i=\sum_{j\in\Neigh(i)}\sigma_j\in\{-8,-6,\dots,8\}.
\label{eq:S}
\end{equation}
Thus $S_i=2n_i-8$.
A general rule on the center and its eight neighbors has $2^9=512$ binary input configurations and $512$ candidate coefficients in its exact multilinear interpolation.
Life treats all permutations of the eight neighbors equally, so its inputs fall into $2\times9=18$ classes labeled by the central state and neighbor count.
An exact interpolation respecting this symmetry has the form $f^{\mathrm{Life}}(S_i,\sigma_i)=A(S_i)+\sigma_i B(S_i)$.
Each polynomial needs at most degree eight on the nine allowed values of $S_i$, giving $18$ independent coefficients in the general permutation-symmetric form.
For B3/S23, the unique polynomial of degree at most eight in $S_i$ and at most one in $\sigma_i$ is
\begin{equation}
\begin{aligned}
f^{\mathrm{Life}}(S,\sigma)
&=-1+\frac{\bigl[(1+\sigma)(S+2)-4(S+4)\bigr]}{368640}\\
&\quad\times(S+8)(S+6)S(S-2)(S-4)\\
&\quad\times(S-6)(S-8).
\end{aligned}
\label{eq:life-exact-polynomial}
\end{equation}
As a CA rule, this polynomial is used only for $S_i\in\{-8,-6,\ldots,8\}$ and $\sigma_i\in\{\pm1\}$.
At these inputs, $\sigma_i(t+1)=f^{\mathrm{Life}}(S_i(t),\sigma_i(t))$.
Direct substitution gives $\sigma_i$ at $S_i=-4$ ($n_i=2$), $+1$ at $S_i=-2$ ($n_i=3$), and $-1$ at the other seven values.
The polynomial also has values between these discrete inputs, but they do not define additional CA states.
The $18$ classes cover all $512$ local binary configurations; an explicit formula for Life need not display $18$ separate terms.

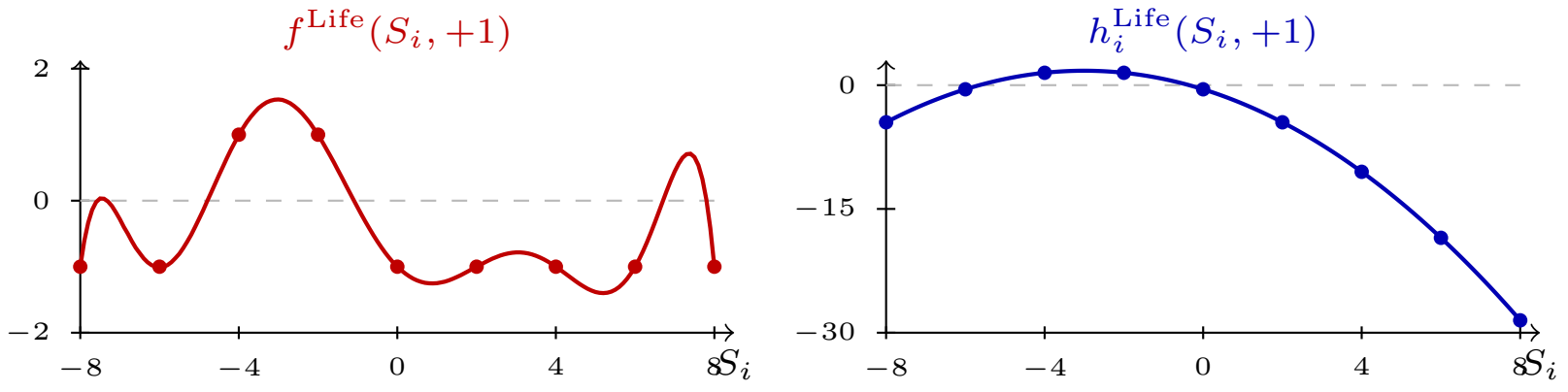
\begin{figure*}[t]
\centering
\begin{tikzpicture}[x=0.90cm,y=0.72cm]
  \pgfmathdeclarefunction{lifefplus}{1}{%
    \pgfmathparse{-1-((#1+8)/8)*((#1+6)/8)*((#1+6)/8)*(#1/8)*((#1-2)/8)*((#1-4)/8)*((#1-6)/8)*((#1-8)/8)*91.02222222}}
  \pgfmathdeclarefunction{lifehplus}{1}{%
    \pgfmathparse{-0.5-1.5*#1-0.25*(#1)*(#1)}}
  \node[anchor=west,font=\small\bfseries] at (-2.60,3.05) {(b)};
  \begin{scope}[shift={(0,0)}]
    \node[font=\scriptsize,red!75!black] at (2.40,2.86) {$f^{\mathrm{Life}}(S_i,+1)$};
    \draw[->] (0,0) -- (4.95,0) node[below,font=\scriptsize] {$S_i$};
    \draw[->] (0,0) -- (0,2.58);
    \foreach \v/\y in {-2/0,0/1.25,2/2.5}{%
      \draw (-0.07,\y) -- (0.07,\y);
      \node[anchor=east,font=\tiny] at (-0.10,\y) {$\v$};}
    \draw[gray!55,dashed] (0,1.25) -- (4.8,1.25);
    \draw[red!75!black,thick] plot[domain=-8:8,samples=161,variable=\x]
      ({0.3*(\x+8)},{0.625*(lifefplus(\x)+2)});
    \foreach \v in {-8,-4,0,4,8}{%
      \draw ({0.3*(\v+8)},0.06) -- ({0.3*(\v+8)},-0.06);
      \node[below,font=\tiny] at ({0.3*(\v+8)},-0.08) {$\v$};}
    \foreach \Sv/\fv in {-8/-1,-6/-1,-4/1,-2/1,0/-1,2/-1,4/-1,6/-1,8/-1}{%
      \fill[red!75!black] ({0.3*(\Sv+8)},{0.625*(\fv+2)}) circle (1.4pt);}
  \end{scope}
  \begin{scope}[shift={(6.10,0)}]
    \node[font=\scriptsize,blue!70!black] at (2.40,2.86) {$h_i^{\mathrm{Life}}(S_i,+1)$};
    \draw[->] (0,0) -- (4.95,0) node[below,font=\scriptsize] {$S_i$};
    \draw[->] (0,0) -- (0,2.58);
    \foreach \v/\y in {-30/0,-15/1.171875,0/2.34375}{%
      \draw (-0.07,\y) -- (0.07,\y);
      \node[anchor=east,font=\tiny] at (-0.10,\y) {$\v$};}
    \draw[gray!55,dashed] (0,2.34375) -- (4.8,2.34375);
    \draw[blue!70!black,thick] plot[domain=-8:8,samples=161,variable=\x]
      ({0.3*(\x+8)},{0.078125*(lifehplus(\x)+30)});
    \foreach \v in {-8,-4,0,4,8}{%
      \draw ({0.3*(\v+8)},0.06) -- ({0.3*(\v+8)},-0.06);
      \node[below,font=\tiny] at ({0.3*(\v+8)},-0.08) {$\v$};}
    \foreach \Sv/\hv in {-8/-4.5,-6/-0.5,-4/1.5,-2/1.5,0/-0.5,2/-4.5,4/-10.5,6/-18.5,8/-28.5}{%
      \fill[blue!70!black] ({0.3*(\Sv+8)},{0.078125*(\hv+30)}) circle (1.4pt);}
  \end{scope}
  \node[anchor=west,font=\small\bfseries] at (-2.60,6.20) {(a)};
  \begin{scope}[shift={(0,3.45)}]
  \foreach \kk/\Sv/\hM/\fM/\hP/\fP [count=\k from 0] in {%
      0/-8/-8.5/0/-4.5/0, 1/-6/-3.5/0/-0.5/0, 2/-4/-0.5/0/1.5/1,
      3/-2/0.5/1/1.5/1, 4/0/-0.5/0/-0.5/0, 5/2/-3.5/0/-4.5/0,
      6/4/-8.5/0/-10.5/0, 7/6/-15.5/0/-18.5/0, 8/8/-24.5/0/-28.5/0}{%
    \node[font=\scriptsize] at (\k+0.5,2.62) {$\kk$};
    \node[font=\scriptsize] at (\k+0.5,2.12) {$\Sv$};
    \ifnum\fM=1 \def\fillM{black!85}\def\txtM{white}\else \def\fillM{white}\def\txtM{black}\fi
    \filldraw[draw=black!55,line width=0.3pt,fill=\fillM] (\k,1.05) rectangle ++(1,0.72);
    \node[text=\txtM,font=\scriptsize] at (\k+0.5,1.41) {$\hM$};
    \ifnum\fP=1 \def\fillP{black!85}\def\txtP{white}\else \def\fillP{white}\def\txtP{black}\fi
    \filldraw[draw=black!55,line width=0.3pt,fill=\fillP] (\k,0.10) rectangle ++(1,0.72);
    \node[text=\txtP,font=\scriptsize] at (\k+0.5,0.46) {$\hP$};
  }
  \node[anchor=east,font=\scriptsize] at (-0.10,2.62) {$n_i$};
  \node[anchor=east,font=\scriptsize] at (-0.10,2.12) {$S_i$};
  \node[anchor=east,font=\scriptsize] at (-0.10,1.41) {Dead center $\sigma_i=-1$};
  \node[anchor=east,font=\scriptsize] at (-0.10,0.46) {Living center $\sigma_i=+1$};
  \node[anchor=west,font=\scriptsize] at (9.15,1.41) {Black: alive next};
  \node[anchor=west,font=\scriptsize] at (9.15,0.46) {White: dead next};
  \end{scope}
\end{tikzpicture}
\caption{(a) Field values from Eq.~\eqref{eq:hlife} for all $18$ neighbor-count and central-state classes, which cover the $512$ local binary configurations; $S_i=2n_i-8$. Black marks a living cell in the next generation. Only the output at $n_i=2$ depends on the central state. (b) Exact interpolation $f^{\mathrm{Life}}$ (red) and quadratic field $h_i^{\mathrm{Life}}$ (blue) as functions of $S_i$ for $\sigma_i=+1$, shown on separate vertical scales. Solid points mark the nine allowed values of $S_i$. Between these points the curves are polynomial extensions and do not define additional CA inputs. At the allowed points, $f^{\mathrm{Life}}=\sgn h_i^{\mathrm{Life}}$, although their values generally differ.}
\label{fig:life-signs}
\end{figure*}

With $\sgn$, only the field sign must agree with the rule.
The B3/S23 rule then has a quadratic field built from $1,S_i,S_i^2,$ and $\sigma_iS_i$:
\begin{equation}
h_i^{\mathrm{Life}}=-\frac{1}{2}-\frac{5}{4}S_i-\frac{1}{4}S_i^{2}-\frac{1}{4}\sigma_i S_i .
\label{eq:hlife}
\end{equation}
For each of the $18$ input classes, $h_i^{\mathrm{Life}}$ is nonzero and $f^{\mathrm{Life}}(S_i,\sigma_i)=\sgn(h_i^{\mathrm{Life}})$; symmetry then establishes the rule for all $512$ local configurations.
The minimum sign margin over these classes is $\gamma=\tfrac12$ in Eq.~\eqref{eq:margin}.
With the basis normalized as $1$, $S_i/8$, $S_i^2/64$, and $\sigma_iS_i/8$, each basis function is bounded by $1$, so $K=4$ and errors below $\epsilon=\tfrac18$ in these normalized coefficients leave every sign unchanged.
This bound concerns errors in the coefficients of the field; errors in individual couplings must be assessed through the field they generate.
Figure~\ref{fig:life-signs}(a) lists the field for all $18$ combinations of neighbor count and central state.
At $n_i=2$ the next state equals the central state; at $n_i=3$ it is $+1$ for either central state; at every other neighbor count it is $-1$.
Figure~\ref{fig:life-signs}(b) compares the two functions between allowed values of $S_i$; only the solid points correspond to allowed neighbor magnetizations.
Exact interpolation fixes the output values, while the four-term quadratic field needs only the correct signs and has a finite sign margin.

The triangle construction in Sec.~\ref{sec:recip} guarantees a representation with $J_{ij}=J_{ji}$, but its edge contributions retain the full target field.
For Life, the permutation symmetry of the eight neighbors allows a more compact formula built from $S_i$ and common-neighbor spins.
We construct couplings with $J_{ij}=J_{ji}$ that generate Eq.~\eqref{eq:hlife} directly.
Take $h_i^{(0)}=-\tfrac12$ and define the Moore adjacency matrix $M_{ij}=M_{ji}\in\{0,1\}$.
Here $M_{ij}=1$ for $j\in\Neigh(i)$ and $M_{ii}=0$.
A symmetric term in $S_i+S_j$ and a term involving common neighbors give
\begin{equation}
\begin{aligned}
J_{ij}[\bsig]
={}&-\frac54M_{ij}-\frac14M_{ij}(S_i+S_j)\\
&+\frac14\sum_kM_{ik}M_{jk}\sigma_k,\quad i\ne j.
\end{aligned}
\label{eq:Jsym}
\end{equation}
Set $J_{ii}=0$.
Each term is invariant under $i\leftrightarrow j$, so $J_{ij}=J_{ji}$ for every configuration.
Their field sum equals Eq.~\eqref{eq:hlife} identically, as the following cancellation shows.

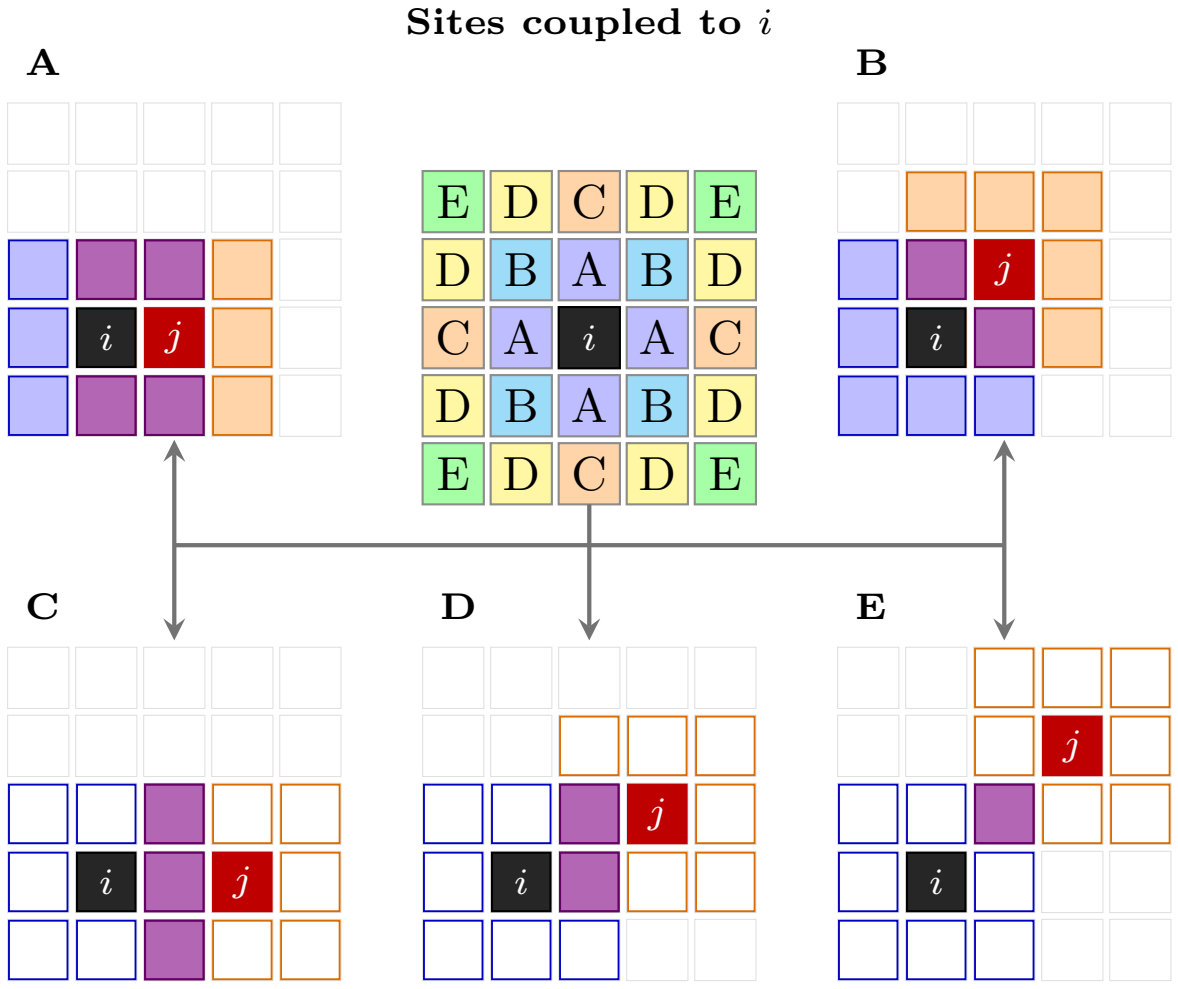
\begin{figure}[t]
\centering
\begin{tikzpicture}[x=0.45cm,y=0.45cm,>=stealth]
  \def\pairpanel#1#2#3#4#5#6{%
    \begin{scope}[shift={(#4,#5)}]
      \node[anchor=west,font=\scriptsize\bfseries] at (-1.45,4.05) {#1};
      \foreach \xx in {-1,0,1,2,3}{%
        \foreach \yy in {-1,0,1,2,3}{%
          \draw[black!12,line width=0.2pt]
            (\xx-0.45,\yy-0.45) rectangle (\xx+0.45,\yy+0.45);}}
      \ifnum#2=1 \def\ifill{blue!26}\def\jfill{orange!34}%
      \else \def\ifill{white}\def\jfill{white}\fi
      \foreach \xx/\yy in {1/0,-1/0,0/1,0/-1,1/1,1/-1,-1/1,-1/-1}{%
        \filldraw[fill=\ifill,draw=blue!75!black,line width=0.35pt]
          (\xx-0.43,\yy-0.43) rectangle (\xx+0.43,\yy+0.43);}
      \foreach \xx/\yy in {1/0,-1/0,0/1,0/-1,1/1,1/-1,-1/1,-1/-1}{%
        \filldraw[fill=\jfill,draw=orange!85!black,line width=0.35pt]
          (#2+\xx-0.43,#3+\yy-0.43) rectangle (#2+\xx+0.43,#3+\yy+0.43);}
      \foreach \xx/\yy in {#6}{%
        \filldraw[fill=violet!60,draw=violet!80!black,line width=0.4pt]
          (\xx-0.43,\yy-0.43) rectangle (\xx+0.43,\yy+0.43);}
      \filldraw[fill=black!85,draw=black] (-0.43,-0.43) rectangle (0.43,0.43);
      \node[text=white,font=\scriptsize] at (0,0) {$i$};
      \filldraw[fill=red!75!black,draw=red!75!black]
        (#2-0.43,#3-0.43) rectangle (#2+0.43,#3+0.43);
      \node[text=white,font=\scriptsize] at (#2,#3) {$j$};
    \end{scope}}
  \begin{scope}[shift={(0,8)}]
    \node[font=\scriptsize\bfseries] at (0,4.60) {Sites coupled to $i$};
    \foreach \xx/\yy in {1/0,-1/0,0/1,0/-1}{%
      \filldraw[fill=blue!26,draw=black!45] (\xx-0.45,\yy-0.45) rectangle (\xx+0.45,\yy+0.45);
      \node at (\xx,\yy) {A};}
    \foreach \xx/\yy in {1/1,1/-1,-1/1,-1/-1}{%
      \filldraw[fill=cyan!35,draw=black!45] (\xx-0.45,\yy-0.45) rectangle (\xx+0.45,\yy+0.45);
      \node at (\xx,\yy) {B};}
    \foreach \xx/\yy in {2/0,-2/0,0/2,0/-2}{%
      \filldraw[fill=orange!34,draw=black!45] (\xx-0.45,\yy-0.45) rectangle (\xx+0.45,\yy+0.45);
      \node at (\xx,\yy) {C};}
    \foreach \xx/\yy in {2/1,2/-1,-2/1,-2/-1,1/2,-1/2,1/-2,-1/-2}{%
      \filldraw[fill=yellow!45,draw=black!45] (\xx-0.45,\yy-0.45) rectangle (\xx+0.45,\yy+0.45);
      \node at (\xx,\yy) {D};}
    \foreach \xx/\yy in {2/2,2/-2,-2/2,-2/-2}{%
      \filldraw[fill=green!35,draw=black!45] (\xx-0.45,\yy-0.45) rectangle (\xx+0.45,\yy+0.45);
      \node at (\xx,\yy) {E};}
    \filldraw[fill=black!85,draw=black] (-0.45,-0.45) rectangle (0.45,0.45);
    \node[text=white,font=\scriptsize] at (0,0) {$i$};
  \end{scope}
  \draw[thick,black!55] (0,5.55) -- (0,4.95);
  \draw[thick,black!55] (-6.10,4.95) -- (6.10,4.95);
  \draw[<->,thick,black!55] (-6.10,3.55) -- (-6.10,6.50);
  \draw[<->,thick,black!55] (6.10,3.55) -- (6.10,6.50);
  \draw[->,thick,black!55] (0,4.95) -- (0,3.55);
  \pairpanel{A}{1}{0}{-7.1}{8}{0/1,0/-1,1/1,1/-1}
  \pairpanel{B}{1}{1}{5.1}{8}{0/1,1/0}
  \pairpanel{C}{2}{0}{-7.1}{0}{1/-1,1/0,1/1}
  \pairpanel{D}{2}{1}{-1.0}{0}{1/0,1/1}
  \pairpanel{E}{2}{2}{5.1}{0}{1/1}
\end{tikzpicture}
\caption{Interaction range and neighborhood overlap for Life. The upper center panel shows the $24$ positions $j$ for which $J_{ij}$ can be nonzero and labels them by class; each surrounding panel draws one representative displacement from a class, with A and B in the upper row and C--E in the lower row. In A and B, both $S_i+S_j$ and common-neighbor spins contribute to $J_{ij}$ in Eq.~\eqref{eq:Jsym}. In C--E, only common-neighbor spins contribute.}
\label{fig:range}
\end{figure}

In $\sum_jJ_{ij}\sigma_j$, the first term of Eq.~\eqref{eq:Jsym} gives $-5S_i/4$.
The second gives $-S_i^2/4-\sum_{j\in\Neigh(i)}\sigma_jS_j/4$.
The common-neighbor term gives $+\sum_{j\in\Neigh(i)}\sigma_jS_j/4-\sigma_iS_i/4$; the last contribution arises because $J_{ii}=0$ excludes the diagonal element.
The neighbor-magnetization sums cancel, and adding $h_i^{(0)}=-1/2$ recovers Eq.~\eqref{eq:hlife} for every configuration.
Substitution into Eqs.~\eqref{eq:ham} and \eqref{eq:update} defines a Life-specific energy functional and the prescribed synchronous dynamics; the constant field contributes $+\tfrac12\sum_i\sigma_i$ to the energy.
The common-neighbor term permits coupling edges over two Moore steps, as Fig.~\ref{fig:range} shows.
Appendix~\ref{app:compact-five} applies the same symmetry-based construction to other two-dimensional rules, using quadratic or cubic fields as needed.

Fix $i=(0,0)$.
The overview in Fig.~\ref{fig:range} shows the $24$ positions $j$ for which $J_{ij}$ can be nonzero for some configuration.
Panels A--E show one displacement from each class and the spins entering $J_{ij}$.
Rotations and reflections give the other positions.
The figure applies to an infinite square lattice or a periodic lattice with both side lengths at least $5$.

In Fig.~\ref{fig:range}, the purple cells form $K_{ij}=\Neigh(i)\cap\Neigh(j)$.
For classes A and B, $J_{ij}=-(5+S_i+S_j)/4+\sum_{k\in K_{ij}}\sigma_k/4$.
For classes C--E, $J_{ij}=\sum_{k\in K_{ij}}\sigma_k/4$.
More distant sites are neither adjacent to $i$ nor share a Moore neighbor with it, so $J_{ij}=0$.
By definition, $J_{ii}=0$.


\section{Discussion}
We have rewritten a synchronous binary CA update as a condition on the sign of a local field that is rebuilt from the configuration at each step.
In an Ising or Hopfield model the couplings are fixed in advance and the collective behavior follows from that single set; here they follow the configuration, so no one set of couplings describes the rule.
The mapping is a dictionary between two descriptions of the same process: rule complexity in the CA language and interaction complexity in the Ising language, with the correspondence exact for every configuration.

The construction is a general existence result rather than an optimal one.
Every rule on a finite input set is covered once each site lies in a triangle of the coupling graph, and for any prescribed target field the proof produces an explicit representation with $J_{ij}=J_{ji}$; it does not claim that this representation is the simplest.
Whether a simple one exists is a separate question, and it is not hopeless: for Life the same idea collapses to a four-term quadratic field and a three-term coupling formula, and in Appendix~\ref{app:compact-five} four of the five two-dimensional rules fall into the same quadratic block while Day\&Night needs a cubic one.
A rule without this neighbor-count symmetry keeps the general form.

No single energy functional decreases along the trajectory, because the functional that the step follows is rebuilt at every step.
The representation therefore does not explain a structure through a landscape fixed once and for all.
What it provides is a language in which interactions can be written, compared, and modified.

Two questions follow.
Since the couplings are not unique, the first is which statements about them are independent of the representation; a designed interaction is hard to interpret until that is settled.
The second is the converse direction: rather than reading the interactions off a given rule, one can ask which stationary, oscillating, or propagating structures a given interaction structure supports.
The mapping above makes that question well posed; it does not answer it.
\begin{acknowledgments} This work is supported by the National Key R\&D Program of China (Grant No. 2022YFA1405302), the National Natural Science Foundation of China (Grants No. 12675031 and No. 12174358), and NSAF (Grant No. U2330401). \end{acknowledgments}

\clearpage
\onecolumngrid
\appendix
\section{One-dimensional rules: triangle construction}\label{app:eca-ising}

This appendix applies the triangle construction to five elementary rules on a one-dimensional chain.
Let $+1$ and $-1$ encode the bits $1$ and $0$, respectively.
An elementary rule number lists outputs for inputs $111,110,101,100,011,010,001,000$; for example, Rule 30 is $\mathtt{00011110}_2$.
We use an infinite chain or a periodic chain of length $L\ge5$, with synchronous updates.
For each three-site input, the field need only satisfy
\begin{equation}
h_i\ne0,\qquad
\sigma_i(t+1)=\sgn h_i[\bsig(t)] ,
\label{eq:eca-sign}
\end{equation}
Table~\ref{tab:eca-ising} gives the fields and their bonds, with $h_i^{(0)}=J_{ii}=0$ for every rule.

Allowing the distance-two bond between $i-1$ and $i+1$ makes $(i-1,i,i+1)$ an allowed triangle; Eq.~\eqref{eq:triangleJ} then gives
\begin{equation}
\begin{aligned}
J^{[i]}_{i,i+1}=\tfrac12\sigma_{i+1}h_i,
J^{[i]}_{i,i-1}&=\tfrac12\sigma_{i-1}h_i,
J^{[i]}_{i+1,i-1}=-\tfrac12\sigma_i\sigma_{i+1}\sigma_{i-1}h_i,
\end{aligned}
\label{eq:eca-bonds}
\end{equation}
Summing these contributions over centers gives the bonds $J_{uv}=\sum_iJ^{[i]}_{uv}$ with range at most two, and $J_{uv}=J_{vu}$.

\begin{table}[htbp]
\centering
\footnotesize
\setlength{\tabcolsep}{3pt}
\renewcommand{\arraystretch}{1.15}
\begin{tabular}{@{}l l l l@{}}
\toprule
Rule & $h_i$ & $J_{i,i+1}$ & $J_{i+1,i-1}$ \\
\midrule
\parbox[t]{1.25cm}{\raggedright Rule 30} &
\parbox[t]{4.3cm}{\raggedright $-\sigma_{i-1}(1+\sigma_i+\sigma_{i+1})$} &
\parbox[t]{6.4cm}{\raggedright $-\tfrac12\bigl[\sigma_{i-1}(1+\sigma_{i+1}+\sigma_i\sigma_{i+1})+1+\sigma_{i+1}+\sigma_{i+2}\bigr]$} &
\parbox[t]{3.35cm}{\raggedright $\tfrac12(\sigma_i+\sigma_{i+1}+\sigma_i\sigma_{i+1})$} \\
\midrule
\parbox[t]{1.25cm}{\raggedright Rule 90} &
\parbox[t]{4.3cm}{\raggedright $-\sigma_{i-1}\sigma_{i+1}$} &
\parbox[t]{6.4cm}{\raggedright $-\tfrac12(\sigma_{i-1}+\sigma_{i+2})$} &
\parbox[t]{3.35cm}{\raggedright $\tfrac12\sigma_i$} \\
\midrule
\parbox[t]{1.25cm}{\raggedright Rule 110} &
\parbox[t]{4.3cm}{\raggedright $(1-\sigma_{i-1})(1+\sigma_i+\sigma_{i+1})-\sigma_i\sigma_{i+1}$} &
\parbox[t]{6.4cm}{\raggedright $\tfrac12\bigl[-\sigma_{i-1}(1+\sigma_{i+1}+\sigma_i\sigma_{i+1})+2\sigma_i\sigma_{i+1}+\sigma_{i+2}(\sigma_i-1-\sigma_i\sigma_{i+1})\bigr]$} &
\parbox[t]{3.35cm}{\raggedright $\tfrac12\bigl[\sigma_{i-1}+(1-\sigma_{i-1})(\sigma_i+\sigma_{i+1}+\sigma_i\sigma_{i+1})\bigr]$} \\
\midrule
\parbox[t]{1.25cm}{\raggedright Rule 150} &
\parbox[t]{4.3cm}{\raggedright $\sigma_{i-1}\sigma_i\sigma_{i+1}$} &
\parbox[t]{6.4cm}{\raggedright $\tfrac12(\sigma_{i-1}\sigma_i+\sigma_{i+1}\sigma_{i+2})$} &
\parbox[t]{3.35cm}{\raggedright $-\tfrac12$} \\
\midrule
\parbox[t]{1.25cm}{\raggedright Rule 184} &
\parbox[t]{4.3cm}{\raggedright $\sigma_{i-1}(1-\sigma_i)+\sigma_{i+1}(1+\sigma_i)$} &
\parbox[t]{6.4cm}{\raggedright $\tfrac12\bigl[2+\sigma_i-\sigma_{i+1}+\sigma_{i-1}\sigma_{i+1}(1-\sigma_i)+\sigma_i\sigma_{i+2}(1+\sigma_{i+1})\bigr]$} &
\parbox[t]{3.35cm}{\raggedright $\tfrac12\bigl[\sigma_{i+1}(1-\sigma_i)-\sigma_{i-1}(1+\sigma_i)\bigr]$} \\
\bottomrule
\end{tabular}
\caption{Fields and bonds for five one-dimensional rules after summing over triangle centers. The nearest-neighbor bond $J_{i,i+1}$ receives contributions from both endpoints; $J_{i+1,i-1}$ is the base bond of the triangle centered at $i$.}
\label{tab:eca-ising}
\end{table}

By Eq.~\eqref{eq:recipgeneral}, these bonds obey $\sum_jJ_{ij}\sigma_j=h_i$ for every configuration, so Eq.~\eqref{eq:update} implements each rule exactly.

\section{Two-dimensional rules: symmetry-based couplings}\label{app:compact-five}

The five rules of Table~\ref{tab:ca-fields} depend on the number of living neighbors and are invariant under permutations of the eight Moore neighbors.
We therefore use $S_i=\sum_{j\in\Neigh(i)}\sigma_j$ to construct their fields and couplings, as we did for Life.
Here $+1$ means alive and $-1$ means dead.
All five rules update synchronously by $\sigma_i(t+1)=\sgn h_i[\bsig(t)]$.
Neither the fields nor the couplings are unique.
For Life, we use the field in Eq.~\eqref{eq:hlife} and the couplings in Eq.~\eqref{eq:Jsym}.

Life, Seeds, Life without Death, and Maze use the quadratic block
\begin{equation}
J_{ij}=aM_{ij}+bM_{ij}(S_i+S_j)-b\sum_kM_{ik}M_{jk}\sigma_k
+\frac{c}{8}M_{ij}\sigma_i\sigma_j,\qquad i\ne j,\quad J_{ii}=0,
\label{eq:compact-four}
\end{equation}
Its field is $h_i=h_i^{(0)}+aS_i+b(S_i^2+\sigma_iS_i)+c\sigma_i$. Day\&Night uses a cubic block,
\begin{equation}
J_{ij}=a\Bigl[M_{ij}(S_i^2+S_j^2)-M_{ij}\bigl(\sigma_jS_i+\sigma_iS_j\bigr)
-\sum_kM_{ik}M_{jk}\sigma_kS_k\Bigr]+\frac{c}{8}M_{ij}\sigma_i\sigma_j,
\label{eq:compact-cubic}
\end{equation}
Its field is $h_i=h_i^{(0)}+aS_i^3-8aS_i+c\sigma_i$. Table~\ref{tab:ca-fields} lists $h_i^{(0)}$, the coupling-generated field $\sum_jJ_{ij}\sigma_j$, and $J_{ij}$ separately.
The constant field $h_i^{(0)}$ does not come from the couplings.
In each row using Eq.~\eqref{eq:compact-four}, the coefficients of $S_i$ and $S_i^2$ are $a$ and $b$.
The coefficient of $M_{ij}\sigma_i\sigma_j$ is $c/8$, which gives $c\sigma_i$ after summation.
In Eq.~\eqref{eq:compact-cubic}, $a$ is the coefficient of $S_i^3$.
Multiplying both $h_i^{(0)}$ and $J_{ij}$ in a row by a positive constant leaves the signs and dynamics unchanged.

\begin{table}[htbp]
\centering
\footnotesize
\setlength{\parindent}{0pt}
\setlength{\tabcolsep}{2pt}
\renewcommand{\arraystretch}{1.25}
\begin{tabular}{@{}l l l l l@{}}
\toprule
Rule & B/S & $h_i^{(0)}$ & $\sum_jJ_{ij}\sigma_j$ ($S=S_i,\;s=\sigma_i$) & $J_{ij}$ ($i\ne j$, $J_{ii}=0$) \\
\midrule
\parbox[t]{1.85cm}{\raggedright Game of Life} & \parbox[t]{2.25cm}{\raggedright B3/S23} & \parbox[t]{0.75cm}{\centering $-\tfrac12$} & \parbox[t]{2.8cm}{\raggedright $-\tfrac54S-\tfrac14S^2-\tfrac14sS$} & \parbox[t]{7.0cm}{\raggedright $-\tfrac54M_{ij}-\tfrac14M_{ij}(S_i+S_j)+\tfrac14\sum_kM_{ik}M_{jk}\sigma_k$} \\
\midrule
\parbox[t]{1.85cm}{\raggedright Seeds} & \parbox[t]{2.25cm}{\raggedright B2/S} & \parbox[t]{0.75cm}{\centering $-20$} & \parbox[t]{2.8cm}{\raggedright $-9S-S^2-sS-6s$} & \parbox[t]{7.0cm}{\raggedright $-9M_{ij}-M_{ij}(S_i+S_j)+\sum_kM_{ik}M_{jk}\sigma_k-\tfrac34M_{ij}\sigma_i\sigma_j$} \\
\midrule
\parbox[t]{1.85cm}{\raggedright Life without Death} & \parbox[t]{2.25cm}{\raggedright B3/S012345678} & \parbox[t]{0.75cm}{\centering $56$} & \parbox[t]{2.8cm}{\raggedright $-5S-S^2-sS+58s$} & \parbox[t]{7.0cm}{\raggedright $-5M_{ij}-M_{ij}(S_i+S_j)+\sum_kM_{ik}M_{jk}\sigma_k+\tfrac{29}{4}M_{ij}\sigma_i\sigma_j$} \\
\midrule
\parbox[t]{1.85cm}{\raggedright Maze} & \parbox[t]{2.25cm}{\raggedright B3/S12345} & \parbox[t]{0.75cm}{\centering $23$} & \parbox[t]{2.8cm}{\raggedright $-14S-3S^2-3sS+28s$} & \parbox[t]{7.0cm}{\raggedright $-14M_{ij}-3M_{ij}(S_i+S_j)+3\sum_kM_{ik}M_{jk}\sigma_k+\tfrac72M_{ij}\sigma_i\sigma_j$} \\
\midrule
\parbox[t]{1.85cm}{\raggedright Day \& Night} & \parbox[t]{2.25cm}{\raggedright B3678/S34678} & \parbox[t]{0.75cm}{\centering $0$} & \parbox[t]{2.8cm}{\raggedright $\tfrac14S^3-2S+s$} & \parbox[t]{7.0cm}{\raggedright $\tfrac14M_{ij}(S_i^2+S_j^2)-\tfrac14M_{ij}\bigl(\sigma_jS_i+\sigma_iS_j\bigr)-\tfrac14\sum_kM_{ik}M_{jk}\sigma_kS_k+\tfrac18M_{ij}\sigma_i\sigma_j$} \\
\bottomrule
\end{tabular}
\caption{Constant fields, coupling-generated fields, and the couplings for five rules. Adding the third and fourth columns gives $h_i$. In the B/S notation, B lists neighbor counts for birth and S lists counts for survival; Seeds has an empty S set. The first four rows use Eq.~\eqref{eq:compact-four}, with Life also given in Eq.~\eqref{eq:Jsym}. Day\&Night uses Eq.~\eqref{eq:compact-cubic}.}
\label{tab:ca-fields}
\end{table}

Adding the two field columns gives $h_i$.
Its signs agree with all $18$ binary inputs for each rule.
Random evolution on an $8\times8$ periodic lattice also shows no mismatches.
Both checks were performed site by site with a script.

\bibliographystyle{apsrev4-2}
\bibliography{ca_ising_mapping}

@article{Wolfram1983,
  author  = {Wolfram, Stephen},
  title   = {Statistical mechanics of cellular automata},
  journal = {Reviews of Modern Physics},
  volume  = {55},
  pages   = {601--644},
  year    = {1983},
  doi     = {10.1103/RevModPhys.55.601}
}

@book{vonNeumann1966,
  author    = {von Neumann, John},
  editor    = {Burks, Arthur W.},
  title     = {Theory of Self-Reproducing Automata},
  publisher = {University of Illinois Press},
  address   = {Urbana},
  year      = {1966}
}

@article{Wolfram1984,
  author  = {Wolfram, Stephen},
  title   = {Universality and complexity in cellular automata},
  journal = {Physica D: Nonlinear Phenomena},
  volume  = {10},
  number  = {1--2},
  pages   = {1--35},
  year    = {1984},
  doi     = {10.1016/0167-2789(84)90245-8}
}

@article{Creutz1986,
  author  = {Creutz, Michael},
  title   = {Deterministic Ising dynamics},
  journal = {Annals of Physics},
  volume  = {167},
  pages   = {62--72},
  year    = {1986},
  doi     = {10.1016/S0003-4916(86)80006-9}
}

@article{DomanyKinzel1984,
  author  = {Domany, Eytan and Kinzel, Wolfgang},
  title   = {Equivalence of Cellular Automata to Ising Models and Directed Percolation},
  journal = {Physical Review Letters},
  volume  = {53},
  pages   = {311--314},
  year    = {1984},
  doi     = {10.1103/PhysRevLett.53.311}
}

@article{Hopfield1982,
  author  = {Hopfield, John J.},
  title   = {Neural networks and physical systems with emergent collective computational abilities},
  journal = {Proceedings of the National Academy of Sciences},
  volume  = {79},
  number  = {8},
  pages   = {2554--2558},
  year    = {1982},
  doi     = {10.1073/pnas.79.8.2554}
}

@inproceedings{Ramsauer2021,
  author    = {Ramsauer, Hubert and Sch{\"a}fl, Bernhard and Lehner, Johannes and Seidl, Philipp and Widrich, Michael and Adler, Thomas and Gruber, Lukas and Holzleitner, Markus and Pavlovi{\'c}, Milena and Sandve, Geir Kjetil and Greiff, Victor and Kreil, David and Kopp, Michael and Klambauer, G{\"u}nter and Brandstetter, Johannes and Hochreiter, Sepp},
  title     = {Hopfield Networks is All You Need},
  booktitle = {International Conference on Learning Representations},
  year      = {2021},
  eprint    = {2008.02217},
  archivePrefix = {arXiv},
  url       = {https://openreview.net/forum?id=tL89RnzIiCd}
}

@article{Gardner1970,
  author  = {Gardner, Martin},
  title   = {Mathematical Games: The fantastic combinations of John Conway's new solitaire game ``life''},
  journal = {Scientific American},
  volume  = {223},
  number  = {4},
  pages   = {120--123},
  year    = {1970},
  doi     = {10.1038/scientificamerican1070-120}
}

@book{ODonnell2014,
  author    = {O'Donnell, Ryan},
  title     = {Analysis of Boolean Functions},
  publisher = {Cambridge University Press},
  year      = {2014},
  doi       = {10.1017/CBO9781139814782}
}

@article{SchulmanSeiden1978,
  author  = {Schulman, L. S. and Seiden, P. E.},
  title   = {Statistical mechanics of a dynamical system based on Conway's game of {L}ife},
  journal = {Journal of Statistical Physics},
  volume  = {19},
  pages   = {293--314},
  year    = {1978},
  doi     = {10.1007/BF01011727}
}

@article{BennettGrinstein1985,
  author  = {Bennett, Charles H. and Grinstein, G.},
  title   = {Role of Irreversibility in Stabilizing Complex and Nonergodic Behavior in Locally Interacting Discrete Systems},
  journal = {Physical Review Letters},
  volume  = {55},
  pages   = {657--660},
  year    = {1985},
  doi     = {10.1103/PhysRevLett.55.657}
}

@article{GrinsteinJayaprakashHe1985,
  author  = {Grinstein, G. and Jayaprakash, C. and He, Yu},
  title   = {Statistical Mechanics of Probabilistic Cellular Automata},
  journal = {Physical Review Letters},
  volume  = {55},
  pages   = {2527--2530},
  year    = {1985},
  doi     = {10.1103/PhysRevLett.55.2527}
}

@article{NareddyMachta2020,
  author  = {Nareddy, Vahini Reddy and Machta, Jonathan},
  title   = {Kinetic Ising models with self-interaction: Sequential and parallel updating},
  journal = {Physical Review E},
  volume  = {101},
  pages   = {012122},
  year    = {2020},
  doi     = {10.1103/PhysRevE.101.012122}
}

@article{IsraeliGoldenfeld2004,
  author  = {Israeli, Navot and Goldenfeld, Nigel},
  title   = {Computational Irreducibility and the Predictability of Complex Physical Systems},
  journal = {Physical Review Letters},
  volume  = {92},
  pages   = {074105},
  year    = {2004},
  doi     = {10.1103/PhysRevLett.92.074105}
}

@article{RupeCrutchfield2018,
  author  = {Rupe, Adam and Crutchfield, James P.},
  title   = {Local causal states and discrete coherent structures},
  journal = {Chaos: An Interdisciplinary Journal of Nonlinear Science},
  volume  = {28},
  pages   = {075312},
  year    = {2018},
  doi     = {10.1063/1.5021130}
}

@article{GarciaMorales2012,
  author  = {Garc{\'i}a-Morales, Vladimir},
  title   = {Universal map for cellular automata},
  journal = {Physics Letters A},
  volume  = {376},
  number  = {40--41},
  pages   = {2645--2657},
  year    = {2012},
  doi     = {10.1016/j.physleta.2012.07.021}
}

@article{Onsager1944,
  author  = {Onsager, Lars},
  title   = {Crystal Statistics. {I}. A Two-Dimensional Model with an Order-Disorder Transition},
  journal = {Physical Review},
  volume  = {65},
  pages   = {117--149},
  year    = {1944},
  doi     = {10.1103/PhysRev.65.117}
}

@article{WilsonKogut1974,
  author  = {Wilson, Kenneth G. and Kogut, John},
  title   = {The renormalization group and the {$\epsilon$} expansion},
  journal = {Physics Reports},
  volume  = {12},
  pages   = {75--199},
  year    = {1974},
  doi     = {10.1016/0370-1573(74)90023-4}
}
\end{document}